\documentclass[prd,aps,eqsecnum,amsmath,floatfix,nofootinbib,preprint,tightenlines]{revtex4-2}

\usepackage{latexsym}
\usepackage{graphicx}
\usepackage[dvipsnames]{xcolor}

\usepackage{hyperref}

\def\floatcaption#1#2{ \caption{#2 \label{#1}} }

\def\bibi{\bibitem}

\def\ttl#1{{\it #1}}

\def\a{\alpha}
\def\b{\beta}

\def\e{\epsilon}                
\def\g{\gamma}

\def\l{\lambda}
\def\m{\mu}
\def\n{\nu}

\def\p{\pi}                     
\def\t{\tau}

\def\z{\zeta}

\def\L{\Lambda}

\def\S{\Sigma}

\def\cl{{\cal L}}
\def\cm{{\cal M}}

\def\co{{\cal O}}

\def\cbo{{\,\raise-.15ex\Sc [\,}}                       
\def\ltap{\raisebox{-.4ex}{\rlap{$\sim$}} \raisebox{.4ex}{$<$}}   

\def\svev#1{\left\langle #1\right\rangle}       

\def\ddt#1{{\buildrel {\hbox{\LARGE .\kern-2pt.}} \over {#1}}}

\def\ie{\mbox{\it i.e.}}

\def\tr{{\rm tr}\,}

\def\half{{1\over 2}}

\def\myskip{\smallskip\noindent}

\def\SU{{\rm SU}}

\def\hf{\hat{f}}
\def\hB{\hat{B}}

\def\Fig#1{Fig.~\ref{#1}}
\def\mref{\m_{\rm ref}}
\def\gref{g_{\rm ref}}
\def\gmax{g_{0}}
\def\mmax{\m_{0}}

\begin{document}

\begin{center}
{\large\bf What happens at the onset of the conformal sill?}\\[8mm]
Maarten Golterman$^a$ and Yigal Shamir$^b$\\[8 mm]
$^a$Department of Physics and Astronomy, San Francisco State University,\\
San Francisco, CA 94132, USA\\
$^b$Raymond and Beverly Sackler School of Physics and Astronomy,\\
Tel~Aviv University, 69978, Tel~Aviv, Israel\\[8mm]
\end{center}

\begin{quotation}
Gauge theories with an $\SU(N_c)$ gauge group and $N_f$ Dirac fermions in
the fundamental representation are believed to develop a non-trivial infrared
fixed point (IRFP) for values of $N_f$ larger than a critical value
$N_f^*(N_c)$, the conformal ``sill.''   However, the detailed mechanism
by which this IRFP develops is unknown.   In this paper, we investigate two
scenarios for the behavior of the beta function near the regime where the
IRFP occurs, the ``chiral symmetry breaking'' scenario and the ``colliding
fixed point'' scenario.  We find that the chiral symmetry breaking scenario
is consistent with dilaton chiral perturbation theory,
supporting the emergence of a parametrically light dilaton below the sill.
In contrast, for the colliding fixed point  scenario,
most likely no parametrically light dilaton exists.  A key difference
between the two scenarios is the role played by chiral symmetry.
\end{quotation}

\newpage
\vspace{3ex}
\section{\label{intro} Introduction}

Lattice studies of asymptotically free gauge theories with many light
fermionic degrees of freedom (relative to the gauge degrees of freedom)
have revived the interest in gauge theories that are conformal in the infrared
in the chiral limit:  they are believed to develop an infrared
fixed point (IRFP) at some positive value of the gauge coupling $g^2$. For
reviews, see Refs.~\cite{DeGrand:2015zxa,Nogradi:2016qek,Svetitsky:2017xqk,Rummukainen:2022ekh,Lee:2024xhb}.
  For a smaller
number of fermions (as in QCD), chiral symmetry is dynamically broken and
the theory confines.  As the number of fermionic degrees of freedom
is increased, the precise point where the theory transitions from confining
to infrared conformal -- the conformal sill --
is not known, nor is the mechanism
underlying the transition between these two types of dynamical behavior.

In a number of these lattice studies, specifically those with an $\SU(N_c)$
gauge group, a stable light $0^{++}$ meson has been observed in the region
close to the transition to conformality
\cite{sextetconn,sextet1,LSD1,LatKMI,sextet2,LSD2,Kutietal,LSD3fit,LSD3num}.
 It is approximately degenerate
with the pions, at least at the fermion masses employed in these studies.
The situation is very
different from that in QCD, where the $0^{++}$ is a broad resonance that
decays into pions.  This suggests that the mechanism causing the transition
into the conformal window also gives rise to
the emergence of a light dilaton.   Lattice studies of
these theories close to the sill are difficult, because of the walking nature
of the beta function just below the sill in the vicinity of the IRFP, and the
potentially light dilaton needs further study.

For a parametrically
light dilaton close to the sill a consistent effective field theory
framework describing both the dilaton and the pions exists in the form
of dilaton chiral perturbation theory (dChPT),
developed in Refs.~\cite{GSEFT,gammay,LMP}.\footnote{For
related work, see Refs.~\cite{AIP1,AIP2,AIP3,AIPuniverse,AIPLSD,HLS,CT,RZ}.
Some of the conclusions of these papers are in conflict with dChPT,
see Ref.~\cite{pcount}.}  It is thus interesting to confront
various proposed scenarios for the mechanism driving the theory
into the conformal window with dChPT,
to see what can be learned.   This is the aim of the present
paper, in which we will investigate two different models for the behavior
of the beta function near the sill.

We limit ourselves to a theory with gauge group $\SU(N_c)$ and $N_f$ Dirac
fermions in the fundamental representation.
Throughout this paper, we will work in the Veneziano limit \cite{VZlimit},
in which the number of colors $N_c$ and the number of flavors $N_f$
are taken to infinity keeping $n_f=N_f/N_c$ fixed.
The parameter $n_f$ is continuous in the Veneziano limit, and
this allows for a precise definition of the location of the conformal sill:
\begin{equation}
\label{nf}
n_f^*=\lim_{N_c\to\infty}\frac{N_f^*(N_c)}{N_c}\ ,
\end{equation}
where $N_f^*(N_c)$ is the largest value of $N_f$ for which the theory
does not have an infrared fixed point (IRFP).

Let us introduce the two scenarios for the approach to the conformal sill
we will study in this paper.
Each scenario provides a possible description of the approach of the
conformal sill located at $n_f=n_f^*$ from below, $n_f\nearrow n_f^*$.

The first scenario is the ``chiral symmetry breaking'' scenario,
or ChSB scenario for short.  This scenario is characterized
by a beta function for the renormalized gauge coupling
$g^2=g^2(\m)$ behaving near the conformal sill as \cite{latt16}
\begin{equation}
\label{betagc}
\b(g^2) \equiv \m\,\frac{\partial g^2}{\partial\m}
= -a + b(g^2-g_c^2)\ ,
\end{equation}
with $a$, $b$ and $g_c^2$ constants to be discussed below.
We will assume that
\begin{eqnarray}
\label{ab}
a &=& a_0 \,\mbox{sign}(n_f^*-n_f)|n_f^*-n_f|^\eta \ ,
\\
b &=& b_0 \ ,
\nonumber
\end{eqnarray}
with $a_0$, $b_0$ and $\eta$ all positive numbers of order one.   Higher order
corrections in $n_f^*-n_f$ to $a$ and $b$ will not change the conclusions of our
analysis, and we thus omit them for simplicity.

This beta function has a zero at $g_*^2=g_c^2+a/b$;
$g_*^2$ is a putative infrared fixed point (IRFP).
With Eq.~(\ref{ab}), $g_*^2>g_c^2$ for $n_f<n_f^*$, \ie,
below the sill, whereas $g_*^2<g_c^2$ for $n_f$ inside the conformal window,
$n_f>n_f^*$.  Below the sill the coupling thus reaches the value $g_c^2$ before
reaching the IRFP, whereas above the sill the coupling reaches the IRFP first.
We now stipulate that when $g^2$ reaches the critical coupling
$g_c^2$ at some scale $\L$, \ie, $g^2(\L)=g_c^2$, chiral symmetry is
spontaneously broken, and, we assume, confinement sets in \cite{Casher:1979vw}.
The fermions acquire a
``constituent'' mass of  order $\L$, and decouple at scales below this mass;
the IRFP is never reached.
However, conversely, if the IRFP is reached first, chiral symmetry
is not broken, and the theory becomes scale invariant in the infrared.
Clearly, the parameters of our model have been defined
such that $g_*^2=g_c^2$ at $n_f=n_f^*$,
which thus defines the location of the conformal sill. A graphic representation
of this scenario is provided in Figs.~\ref{betafn2} and \ref{betafn3} below
(see Sec.~\ref{chiral}).

The second scenario is the ``colliding fixed point'' scenario,
or CFP scenario for short \cite{KLSS,GRZ,Pomarol:2019aae,Pomarol:2023xcc}.
In this scenario, the behavior of the beta function near the conformal sill is
modeled by
\begin{equation}
\label{betagstar}
\b(g^2(\m)) = -r - s(g^2(\m)-\gmax^2)^2 \ ,
\end{equation}
with
\begin{eqnarray}
\label{r0}
r&=&r_0 \, \mbox{sign}(n_f^*-n_f)|n_f^*-n_f|^\z \ ,\\
s&=&s_0\ ,\nonumber
\end{eqnarray}
with now $r_0$, $s_0$ and $\z$ positive numbers of order one.
$\gmax^2$ is the local maximum of the beta function.
In this model, the conformal sill is located at $n_f=n_f^*$,
where the beta function has an IRFP at $g_*^2=\gmax^2$,
while there is no zero for $n_f<n_f^*$, and there are two
zeros for $n_f>n_f^*$, with the smaller one an IRFP.  In order for the theory to
have a conformal window for $n_f>n_f^*$, chiral symmetry should not be broken
before the IRFP is reached, and thus the critical coupling $g_c^2$
should be larger than $\gmax^2$.
Below the sill, the coupling will never reach any IRFP,
and will start growing faster again for $g^2>\gmax^2$,
eventually breaking chiral symmetry at the scale $\L$ where $g^2(\L)=g_c^2$.
Since the beta function is always negative in this case, $\L$ is smaller than
the scale $\mmax$ at which $g^2(\mmax)=\gmax^2$.   A sketch
of this type of beta function is provided in Fig.~\ref{collidfig} below
(see Sec.~\ref{CFPS}).

These two scenarios differ in two important respects.
In the ChSB scenario, the beta function has a positive slope at the IRFP
when crossing the sill, while in the
CFP scenario, this slope vanishes at the sill.
Assuming the microscopic theory behaves according to one of these two
scenarios,
it should thus be possible to
decide which of these two scenarios is the correct one
with sufficiently precise data from lattice simulations.
Furthermore, the location of the sill in the ChSB scenario
is closely related to the behavior of the
theory with respect to chiral symmetry, whereas in the CFP scenario it is
not; in that case, all that is required is that the scale $\mmax$ is
well separated from, and larger than,
the scale $\L$ associated with chiral symmetry breaking.
We note that the anomalous dimension $\g_{G^2}$ of the gluon-squared
operator $G^2 \equiv\tr(G_{\m\n}G_{\m\n})$ is given by ($\a=g^2/(4\p)$) \cite{JCCM}
\begin{equation}
\label{gGsq}
\g_{G^2}(\a)=\b'(\a)-\frac{\b(\a)}{\a}\ ,
\end{equation}
from which it follows that the slope $\b'(\a)$ is a physical quantity
at the IRFP.

The main goal of this paper is to confront the predictions based on these two
scenarios with those of dChPT. This will
lead to very different conclusions in each case.

After a brief review of the key elements of dChPT and its ``large-mass regime''
in Sec.~\ref{dchpt}, we will discuss this confrontation in detail,
with Sec.~\ref{chiral} devoted to the chiral symmetry breaking scenario and
Sec.~\ref{CFPS} devoted to the colliding fixed point scenario.
We will discuss our findings in Sec.~\ref{discussion}.

\vspace{3ex}
\section{\label{dchpt} Dilaton chiral perturbation theory and hyperscaling}
In this section, we briefly review dChPT at lowest order,
focusing on its application in the
``large-mass'' regime, which will play an important role in subsequent sections.
At lowest order, the lagrangian is given by
\begin{equation}
\label{LdChPT}
\cl=\cl_\p+\cl_\t+\cl_m+\cl_d\ ,
\end{equation}
with
\begin{subequations}
\label{LLO}
\begin{eqnarray}
\cl_\p&=&\frac{\hf_\p^2}{4}\,e^{2\t}\,\tr(\partial_\m\S^\dagger\partial_\m\S)\ ,
\label{LLOa}\\
\cl_\t&=&\frac{\hf_\t^2}{2}\,e^{2\t}\,(\partial_\m\t)^2\ ,\label{LLOb}\\
\cl_m&=&-\half\hf_\p^2\hB_\p m\,e^{y\t}\,\tr(\S+\S^\dagger)\ ,\label{LLOc}\\
\cl_d&=&\hf_\t^2\hB_\t\,e^{4\t}\,c_1(\t-1/4)\ .\label{LLOd}
\end{eqnarray}
\end{subequations}
Here $\S\in\SU(N_f)$ is the usual non-linear field describing the pions, and
$\t$ is the dimensionless field describing the dilaton; $\hf_{\p,\t}$ and
$\hB_{\p,\t}$ are low-energy constants (LECs).  $m$ is the
(renormalized) mass of the fermions in the underlying microscopic theory,
$\g_*=3-y$ is the mass anomalous dimension at the IRFP reached when
$n_f=n_f^*$, and
\begin{equation}
\label{c1}
c_1 \propto (n_f^*-n_f)^\eta\ ,
\end{equation}
with $n_f^*-n_f$ the distance (in theory space) to the sill
and $\eta>0$.   We work in euclidean space.  We note that the $n_f$
dependence of
the parameter $a$ in Eq.~(\ref{ab}) is in accordance with Eq.~(\ref{c1}).
For a detailed discussion of the construction of this lagrangian
and its power counting,
we refer to Refs.~\cite{GSEFT,gammay,LMP,pcount}.\footnote{
Equation~(\ref{LLO}) gives the form of the lagrangian after fixing
the freedom to shift the $\t$ field such that $v=\svev\t=0$ for $m=0$,
see Eq.~(\ref{saddle}) and Refs.~\cite{GSEFT,LMP}.}
The power counting in which $\cl$ is the leading-order part of the dilaton
EFT is defined by
\begin{equation}
\label{powerc}
p^2/\L^2 \sim m/\L \sim (n_f^*-n_f)^\eta ,
\end{equation}
where $\L$ is the chiral symmetry breaking scale.
It is further assumed that $n_f^*-n_f \gg 1/N$ where $N\propto N_f=n_f N_c$,
so that we are close to the Veneziano limit and
$n_f$ can be treated as a continuous small parameter, like $m$.

For $m>0$ the potential $\cl_m$ is minimized by setting  $\S=1$, and
the resulting dilaton potential is $V=\cl_d+\cl_m(\S=1)$, explicitly,
\begin{equation}
\label{pot}
V=\hf_\t^2\hB_\t\,e^{4\t}\,c_1(\t-1/4)-N_f\hf_\p^2\hB_\p m\,e^{y\t}\ .
\end{equation}
This potential is minimized by setting $\svev\t=v$ with $v=v(m)$
the solution of the saddle-point equation
\begin{equation}
\label{saddle}
v\,e^{(1+\g_*)v}=\frac{yN_f\hf_\p^2\hB_\p m}{4\hf_\t^2\hB_\t c_1}
\equiv\frac{ym}{4c_1\cm}\ .
\end{equation}
Here $\hf_{\p,\t}$, $\hB_\p$, $\hB_\t^{1/2}$ are all of order  $\L$,
and thus  $\cm\sim\L$ as well.\footnote{The large-$N_c\sim N_f$
counting works out such that $\cm=\co(1)$ in the Veneziano limit \cite{GSEFT}.}
From Eqs.~(\ref{LLO}) and~(\ref{saddle}) one finds
\begin{subequations}
\label{treelevel}
\begin{eqnarray}
F_\p&=&e^v\hf_\p\ ,\label{treelevela}\\
F_\t&=&e^v\hf_\t\ ,\label{treelevelb}\\
M_\p^2&=&2\hB_\p m\,e^{(1-\g_*)v}=\frac{8}{y}\,c_1\hB_\p\cm\, ve^{2v}\ ,
\label{treelevelc}\\
M_\t^2&=&4c_1\hB_\t\,e^{2v}\left(1+(1+\g_*)v\right)\ .\label{treeleveld}
\end{eqnarray}
\end{subequations}
In Eq.~(\ref{saddle}) $m/\cm$ and $c_1$
are of the  same order in our power counting,
but we are free to consider the regimes in which the ratio $m/(c_1\cm)$
is small or large.

In the {\it small-mass regime}, defined by $m/(c_1\cm)\ll 1$, Eq.~(\ref{saddle})
reduces to $v\approx ym/(4c_1\cm)$, and Eq.~(\ref{treelevel}) reduces to
\begin{subequations}
\label{treelevelsmall}
\begin{eqnarray}
F_\p&\approx&\hf_\p\ ,\label{treelevelsmalla}\\
F_\t&\approx&\hf_\t\ ,\label{treelevelsmallb}\\
M_\p^2&\approx&2\hB_\p m\ ,\label{treelevelsmallc}\\
M_\t^2&\approx&4c_1\hB_\t\ .\label{treelevelsmalld}
\end{eqnarray}
\end{subequations}
We see that $M_\p^2\ll M_\t^2$, while the dilaton mass $M_\t$, in turn,
is still parametrically small compared to other hadron masses
(provided $c_1$ remains parametrically small).
At scales below $M_\t$ the dilaton decouples,
and the pion effective theory is ordinary chiral perturbation theory.

The regime in which we will be interested in this paper is the
{\it large-mass regime}, defined by
$m/(c_1\cm)\gg 1$.   In this regime Eq.~(\ref{saddle}) simplifies to \cite{LMP}
\begin{equation}
\label{saddlelarge}
e^v\approx \left(\frac{ym}{4c_1\cm}\right)^{\frac{1}{1+\g_*}}\ ,
\end{equation}
while Eq.~(\ref{treelevel}) reduces to
\begin{equation}
\label{treelevelF}
\frac{F_\p}{\hf_\p}=\frac{F_\t}{\hf_\t} \approx
\left(\frac{ym}{4c_1\cm}\right)^{\frac{1}{1+\g_*}}\ ,
\end{equation}
and
\begin{subequations}
\label{masses}
\begin{eqnarray}
\frac{M_\p^2}{(4\p F_\p)^2}&\approx&
\frac{8\hB_\p\cm}{y(4-y)(4\p\hf_\p)^2}\,
c_1\log\left(\frac{ym}{4c_1\cm}\right) \ ,
\label{massesa}\\
\frac{M_\t^2}{(4\p F_\t)^2}
&\approx&\frac{4\hB_\t}{(4\p\hf_\t)^2}\,
c_1\log\left(\frac{ym}{4c_1\cm}\right) \ .
\label{massesb}
\end{eqnarray}
\end{subequations}
Equations~(\ref{treelevelF}) and~(\ref{masses}) imply the following important
observations.   First, in the large-mass regime, hadronic quantities like
the decay constants and meson masses exhibit approximate hyperscaling
as a function of the fermion mass $m$, with a
critical exponent equal to $1/(1+\g_*)$;
for the meson masses this holds modulo a universal logarithmic correction.
For a discussion of higher orders in dChPT in the context of the
large-mass regime, see Ref.~\cite{LMP}. The key point is that the ratios
of Eq.~(\ref{masses}) remain small because of the small parameter $c_1$.

In particular, when $m/\cm\sim m/\L$ becomes large, the ratios in Eq.~(\ref{masses})
remain small, as long as (using $4\cm/y\sim\L$)
\begin{equation}
\label{condconv}
c_1\log\left(\frac{m}{c_1\L}\right)\ll 1\ .
\end{equation}
In this large-mass regime, the mass $m$ is no longer an independent
small parameter,
instead the expansion is controlled solely by the small parameter $c_1$.
This leads to the second observation:
the combination in Eq.~(\ref{condconv}) goes to zero when $c_1\to 0$, \ie, when
we approach the conformal sill (see Eq.~(\ref{c1})),
even if the ratio $\L/m$ would approach
zero with some power of $n_f^*-n_f$.   This observation will turn out to be
useful in the next section.

\vspace{3ex}
\section{\label{chiral} Conformality and chiral symmetry}
In this section, we consider the first scenario for the emergence of the
conformal sill: the chiral symmetry breaking (ChSB)
scenario associated with the beta function of Eq.~(\ref{betagc}).
In Sec.~\ref{1stscenario} we discuss the physical picture underlying this
scenario in more detail.   In Sec.~\ref{scaling1st} we confront the
scaling of the chiral symmetry breaking scale $\L$ predicted by the
beta function with the approximate hyperscaling predicted  by dChPT
in the large-mass regime.  In Sec.~\ref{loss} we revisit the validity of
dChPT near the conformal sill in the context of this scenario.

\begin{figure}[t]
\begin{center}
\includegraphics*[width=9cm]{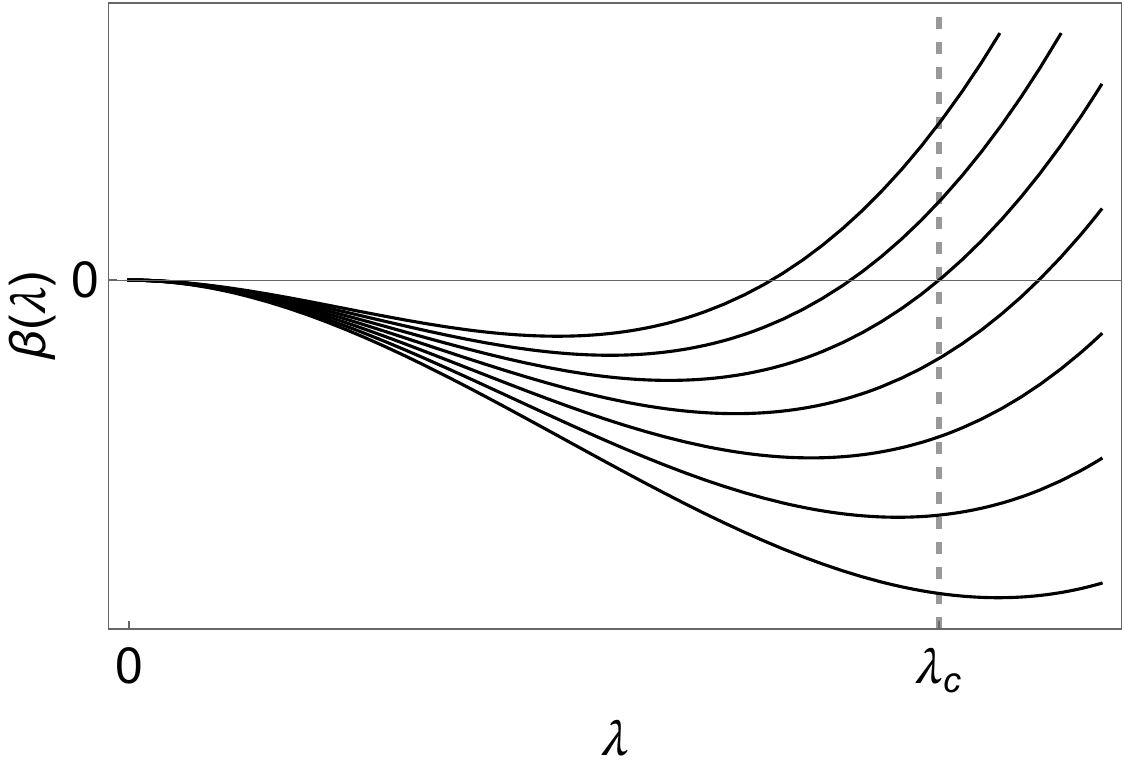}
\end{center}
\begin{quotation}
\floatcaption{betafn2}%
{Two loop beta function and the conformal sill in the Veneziano limit
according to the chiral symmetry breaking scenario of Sec.~\ref{chiral}.
From the bottom up, the curves correspond to increasing $n_f$.
$\l_c$ is the critical coupling for chiral symmetry breaking according
to the gap equation.  The conformal window is entered at a value $n_f^*$
where the zero of the beta function occurs at $\l_c$.}
\end{quotation}
\vspace*{-4ex}
\end{figure}

\subsection{\label{1stscenario} The chiral symmetry breaking scenario}
To visualize the ChSB scenario,\footnote{%
This scenario was presented in Ref.~\cite{latt16}.} we refer to Fig.~\ref{betafn2}.
The actual figure shows the two-loop beta function of the
$\SU(N_c)$ gauge theory
with varying numbers $N_f$ of fundamental-representation flavors in the
Veneziano limit.   Defining the ``Veneziano'' coupling $\l=N_c g^2/(16\p^2)$,
the horizontal axis is the
running coupling $\l=\l(\m)$ and the vertical axis is the beta function.
In terms of $\l$ and $n_f=N_f/N_c$, the two-loop beta function is
\begin{equation}
\label{2loopVen}
\b(\l)=-\frac{2}{3}\left((11-2n_f)\l^2+(34-13n_f)\l^3\right)\ .
\end{equation}
The figure also shows the critical coupling $\l_c$
where chiral symmetry breaking takes place in a walking theory.
To be concrete, according to the gap equation the critical coupling is
\cite{JBW} (for a review, see Ref.~\cite{HS})
\begin{equation}
\label{gc}
g_c^2 = \frac{4\p^2}{3C_2(N_c)} = \frac{8N_c\p^2}{3(N_c^2-1)}\quad
\Rightarrow\quad \l_c=\lim_{N_c\to\infty}\frac{N_c g_c^2}{16\p^2}=\frac{1}{6}\ .
\end{equation}
In this model $g_c^2$ depends on $N_c$ but not on $N_f$,
while $\l_c$ is a fixed number; we depict it
as a (dashed) vertical line in the figure.

The one- and two-loop terms in the beta function~(\ref{2loopVen})
are proportional to $\l^2$ and $\l^3$, respectively.  In asymptotically free
theories the coefficient of $\l^2$
is always negative, and the beta function starts off negative
near the UV fixed point at $\l=0$.  The coefficient of the $\l^3$ term
is also negative for small $n_f$, hence there is no IRFP.
When $n_f$ exceeds a certain value the coefficient of the $\l^3$ term
flips sign, and an IRFP $\l_*$ develops:
a zero of the beta function which is reached from below when $\l$
increases.

When it first appears the IRFP is at $\l_*=\infty$,
and as $n_f$ is further increased the IRFP moves down \cite{BZ}.
As long as $\l_*>\l_c$ chiral symmetry breaking will take place
when the running coupling $\l$ reaches $\l_c$ at the chiral symmetry
breaking scale $\L$, and the IRFP $\l_*$
is never encountered.
The conformal window is entered when the IRFP $\l_*$
becomes equal to the critical coupling $\l_c$.
The corresponding critical number of flavors is denoted $n_f^*$.
For still larger values, $n_f>n_f^*$,
the IRFP moves further to the left so that $\l_*<\l_c$. Hence the
coupling approaches $\l_*$ asymptotically as the renormalization scale
is lowered.  If $m=0$, the theory is IR conformal with
no chiral symmetry breaking.   We note the interplay between chiral
symmetry breaking and the appearance of an IRFP in this scenario.

The IRFP $\l_*$ of the beta function~(\ref{2loopVen})
is equal to $\l_c$ for $n_f=n_f^*=4$,
which defines the conformal sill in this model.  Before moving on,
we note that extrapolating to $N_c=3$ yields a conformal sill
$N_f^*=12$.  In reality, the number of flavors for which the conformal window
is entered is smaller than that, according to the results of Ref.~\cite{Nf10}.
The curves in \Fig{betafn2} corresponds to $n_f$ values varying
from 44/12 to 50/12 in steps of 1/12.  The roughly equal spacings of the
intersections of these lines with the (vertical) $\l_c$ line indicate that
if we describe the beta function in the vicinity of
the point $(\l,\b)=(\l_c,0)$ using Eq.~(\ref{ab}),
the exponent $\eta$ will be close to unity.

The figure we used to describe this scenario is, of course, a cartoon,
as it is based on the two-loop beta function~(\ref{2loopVen}) and
the critical coupling following from the gap equation, Eq.~(\ref{gc}).
However, qualitatively, this scenario is rather robust.
For small enough $N_f$, we
know that chiral symmetry breaking takes place:
the coupling becomes large enough for chiral symmetry breaking, and
confinement, to occur.    For large enough $N_f$ (but still below the value
at which asymptotic freedom is lost), the prediction of the existence of an
IRFP is  reliable \cite{BZ}.   Therefore, somewhere in between there
has to exist a  value of $n_f$ (our continuous parameter in the Veneziano
limit) at which the conformal window is entered, and no chiral
symmetry breaking or confinement takes place.

\begin{figure}[t]
\begin{center}
\includegraphics*[width=8cm]{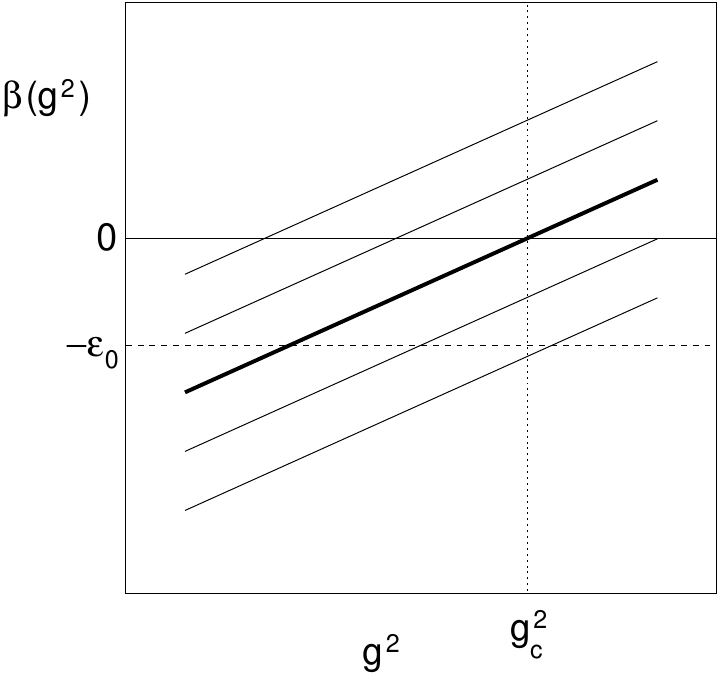}
\end{center}
\begin{quotation}
\floatcaption{betafn3}%
{Blowup plot of the beta function~(\ref{betagc})
near the conformal sill according to the scenario of Sec.~\ref{chiral}.
The inclined parallel lines describe the beta function for different values
of $n_f$, with $n_f$ increasing as we move up in the figure.
The thick line corresponds to $n_f=n_f^*$, where the zero of the
beta function occurs at $g_c^2$.
The lines below (above) it correspond to $n_f<n_f^*$ ($n_f>n_f^*$).
The horizontal (dashed) line indicates the value $\b(g^2)=-\e_0$,
while $\gref^2=\gref^2(n_f)$ is determined by the intersection of
the dashed line with the beta function for the given $n_f$.
As we increase $n_f$ toward $n_f^*$
the value of $\gref^2(n_f)$ gradually moves along this line to the left,
reaching the thick line in the limit $n_f\to n_f^*$.}
\end{quotation}
\vspace*{-4ex}
\end{figure}

Reverting back to the gauge coupling $g^2$ for some fixed $N_c$,
\Fig{betafn3} is a blow up of the small region which controls
the location of the conformal sill.  The figure shows a schematic
representation of the vicinity of the point $(g^2,\b)=(g_c^2,0)$.
The inclined parallel lines describe a small segment of the beta function
for different values of $n_f$,
where $n_f$ is increasing as we go from the bottom upwards in the figure.
In the first few lines shown, $g^2_c$ is reached before
the zero of the beta function at $g^2_*$;
the theory is thus confining and chirally broken.
For a certain critical value, $n_f=n_f^*$, the IRFP $g^2_*$ becomes equal
to the critical coupling $g^2_c$.
The beta function for this critical value is indicated by the thick line.
For $n_f>n_f^*$ the beta function keeps moving upwards,
hence $g^2_*$ becomes smaller than $g^2_c$ and the theory is infrared conformal.
The  actual lines drawn in the figure correspond to the choice $b=b_0$ in
Eqs.~(\ref{betagc}) and~(\ref{ab}), for which the slope is independent of $n_f$,
and the lines are parallel.  In reality, these slopes can depend on $n_f$,
which would lead to a small correction, $b=b_0+\co(n_f^*-n_f)$.  Such a
mild $n_f$ dependence does not change the workings of our scenario.
The same observation applies to the dotted line representing the
critical coupling $g^2=g_c^2$ in the figure: there is no reason
that the critical coupling for chiral symmetry breaking
will be strictly independent of $n_f$.   Again, a mild dependence of $g_c^2$
on $n_f$ does not qualitatively change the scenario.

\subsection{\label{scaling1st} Scaling}
Taking $a>0$, \ie, below the conformal sill,
the solution to Eq.~(\ref{betagc}) can be written in the form
\begin{equation}
\label{mu1mu2}
\frac{\m}{\mref} = \left( \frac{a}{a+b(g^2(\m)-\gref^2)} \right)^{1/b}
\approx \left( \frac{a_0(n_f^*-n_f)^\eta}{b_0(g^2(\m)-\gref^2)} \right)^{1/b_0}
\sim (n_f^*-n_f)^{\eta/b_0} \ ,
\end{equation}
where we used Eq.~(\ref{ab}) in the second step,
and we keep $g^2(\m)-\gref^2 = \co(1)$ in terms of $n_f^*-n_f$.
We will take $\mref$ to be a reference scale, held fixed as a
function of $n_f$, such that
the beta function at $\gref^2=g^2(\mref)$ is already well approximated by
Eq.~(\ref{betagc}).

To be more precise, following Ref.~\cite{latt16}, we introduce an $\e_0>0$
independent of $n_f$, and define $\mref$ by $\b(\gref^2)=-\e_0$
(see the dashed horizontal line in \Fig{betafn3}).
We then take $\e_0$ small enough that the beta function is well approximated
by Eq.~(\ref{betagc}); this is the ``walking'' regime.
For any given $\e_0$ there is a region of small enough $n_f^*-n_f>0$
such that $\gref^2(n_f)<g_c^2$.
We then consider the limit $n_f\to n_f^*$ from below, keeping $\e_0$ fixed.
The beta function moves up in \Fig{betafn3} with increasing $n_f$, and
$\gref^2$ thus moves to the left, increasing the value of $g_c^2-\gref^2$.
Because $\b(g^2_{\rm ref})$
is of order $\e_0$, the denominator in Eq.~(\ref{mu1mu2})
is of order $\e_0$ as well (assuming $b_0\sim\co(1)$ and $a$ small,
{\it cf.} Eq.~(\ref{ab})). The denominator thus has a finite positive limit
for $n_f\to n_f^*$, when we take $\m=\L$, with $g^2(\m=\L)=g_c^2$.

Equation~(\ref{mu1mu2}) leads to a non-trivial prediction:
taking $\m=\L$, we find that the chiral symmetry breaking scale vanishes
at the conformal sill, with a critical exponent $\eta/b_0$:
\begin{equation}
\label{Lcritexp}
\frac{\L}{\mref} \sim (n_f^*-n_f)^{\eta/b_0}\ .
\end{equation}
Therefore, the scale $\L$, which sets the scale for the
LECs $\hf_{\p,\t}$ and $\hB_{\p\t}$, vanishes at the conformal sill
relative to $\mref$.   This is consistent with the absence of any
dynamical scale near the IRFP inside the conformal window.
As we will argue next, by invoking dChPT this critical exponent
can be related to another critical exponent, $\g_*$,
the mass anomalous dimension at the IRFP at the sill of the
conformal window.

We observe that even with $m$ fixed (in units of $\mref$),
and $\L$ scaling as in Eq.~(\ref{Lcritexp}),
we are still in the large-mass regime of dChPT:
for $n_f\to n_f^*$, the left-hand side of Eq.~(\ref{condconv}) goes to zero,
and we are within the range of validity of dChPT.
We can thus take $m/\mref>0$ fixed as we approach the conformal sill.

A second observation is that, as long as $m>0$, chiral symmetry is explicitly
broken, and we thus expect the ratio $F_\p/m$ to smoothly ``cross into'' the
conformal window (where the input mass $m$ is the only available
scale,\footnote{Provided that $g^2(m)$ is close enough to the IRFP that
the ``residual'' slow running can be neglected.} and thus sets the
scale for $F_\p$); $F_\p/m$ is not expected to diverge or vanish at the sill.
Therefore, let us hold $m/\mref$ fixed, and combine Eq.~(\ref{treelevelF})
with Eq.~(\ref{Lcritexp}) (in which we replace $4\cm/y\to\L$ and $\hf_\p\to\L$):
\begin{eqnarray}
\label{combine}
\frac{F_\p}{m}=\frac{F_\p}{\L}\frac{\L}{m}&\sim&
\left(\frac{m}{c_1\L}\right)^{\frac{1}{1+\g_*}}
\,\frac{\L}{\mref}\,\frac{\mref}{m}\\
&\sim&\left( \frac{\mref}{m} \right)^{\frac{\g_*}{1+\g_*}}\,
(n_f^*-n_f)^{\frac{\eta}{1+\g_*}(\g_*/b_0-1)}\ ,
\nonumber
\end{eqnarray}
where in the second step we used Eqs.~(\ref{c1}) and~(\ref{Lcritexp}).
Requiring that $F_\p/m$ stays finite and non-zero for $n_f\to n_f^*$
thus leads to the conclusion that
\begin{equation}
\label{b0g*}
b_0=\g_*\ ,
\end{equation}
and it follows that
\begin{equation}
\label{gb0Fom}
\frac{F_\p}{m} \sim \left( \frac{\mref}{m} \right)^{\frac{\g_*}{1+\g_*}} \ .
\end{equation}
In addition, combining Eq.~(\ref{b0g*}) with Eq.~(\ref{gGsq}) leads to the equality
$\g_{G^2}=\g_*$ at the IRFP.
Rephrasing the argument,
we can write Eq.~(\ref{combine}) without using Eq.~(\ref{Lcritexp}) as
\begin{equation}
\label{combine2}
\frac{F_\p}{m} \sim \left( \frac{\mref}{m} \right)^{\frac{\g_*}{1+\g_*}}\,
\left(\frac{\L}{\mref}\right)^{\frac{\g_*}{1+\g_*}}\,(n_f^*-n_f)^{-\frac{\eta}{1+\g_*}}\ .
\end{equation}
With $F_\p/m$ behaving smoothly as assumed above this leads to the
requirement that $\L$ vanishes with a power of $n_f^*-n_f$,
\begin{equation}
\label{Lreq}
\frac{\L}{\mref}\sim(n_f^*-n_f)^{\eta/\g_*}\ ,
\end{equation}
which is consistent with Eq.~(\ref{Lcritexp}) for $b_0=\g_*$.

Let us compare this with standard hyperscaling arguments, which apply inside
the conformal window at scales much smaller than $\mref$, where $m$ is
the only relevant scale.   Under the
assumption that the mass anomalous dimension $\g(g^2)\approx \g_*$
is approximately constant when $-\e_0<\b(g^2)<0$, standard hyperscaling
implies\footnote{%
  See for example Refs.~\cite{Miransky:1998dh,DelDebbio:2010ze}.}
\begin{equation}
\label{sthyper}
\frac{F_\p}{\mref}\sim \left(\frac{m}{\mref}\right)^{1/(1+\g_*)}\ ,
\end{equation}
from which Eq.~(\ref{gb0Fom}) immediately follows.

The key point is that dChPT predicts the same hyperscaling also just
below the conformal sill, where $n_f<n_f^*$ and chiral symmetry is still
broken, {\it cf.} Eq.~(\ref{treelevelF}).   This makes it natural to assume that the
ratio  $F_\p/m$ should be smooth across the sill, as we have required in our
argument leading to Eq.~(\ref{gb0Fom}).

\subsection{\label{loss} Validity of dChPT near the sill}
Equation~(\ref{gb0Fom}) implies that the chiral symmetry breaking scale $\L$
vanishes as $n_f\to n_f^*$ from below, in units of $\mref$.
This raises the question whether
dChPT remains valid while approaching the conformal window.
Here we briefly  explain why this is the case
for any $n_f<n_f^*$, as long as we are in the region where $n_f^*-n_f$
is small enough for the dilaton to become parametrically light.\footnote{%
Of course, if $n_f^*-n_f$
becomes too large for the dilaton to be light compared to other hadrons, dChPT
transitions into standard ChPT, as long as the fermion mass $m$ remains
small compared to $\L$.}

The expansion parameters for dChPT in the large-mass regime are the two ratios
of Eq.~(\ref{masses}).   This is the relevant regime, because
when we send $n_f\to n_f^*$, $c_1$ goes to zero according to Eq.~(\ref{c1}),
and the ratio $m/(c_1\cm)$ becomes large if we keep $m$ fixed in terms
of $\mref$, as we did in the argument leading up to Eq.~(\ref{gb0Fom}).
With $\hf_\p\sim\hf_\t\sim \hB_\p\sim\hB_\t^{1/2}\sim\cm\sim\L$, the
dependence on $\L$ drops out of the ratios in Eq.~(\ref{masses}),
and the smallness of these ratios is completely
controlled by the smallness of $c_1$.   In other words, the meson masses
$M_\p$ and $M_\t$ remain parametrically light compared to $\L$
while approaching the conformal
sill \cite{LMP}.   If we consider a quantity, like a scattering  amplitude,
that depends on external momenta, generically denoted by $p$,
we have to require that $p^2/(4\p F_\p)^2$ remains small as well.
We thus identify a common expansion parameter
\begin{equation}
\label{eps}
\e\sim\frac{M_\p^2}{(4\p F_\p)^2}\sim\frac{M_\t^2}{(4\p F_\t)^2}
\sim \frac{p^2}{(4\p F_\p)^2}\sim (n_f^*-n_f)^\eta\ ,
\end{equation}
where we have neglected subleading logarithmic dependence on $n_f^*-n_f$.

At higher orders in dChPT, new LECs appear.  It follows from our power counting
that a term appearing in the
higher-order dChPT lagrangian at order N$^k$LO, $k\ge 1$, should have the form
\begin{equation}
\label{NkLO}
\e^{k+1}\L^4\sim (n_f^*-n_f)^{\eta(k+1+4/\g_*)}\,\mref^4\ .
\end{equation}
As we go to higher orders, there will be many LECs with a negative
mass dimension, hence they will scale
like some negative power of $n_f^*-n_f$ when expressed in units of $\m_f$.
For example, at N$^k$LO there will be a term
of the schematic form $C_k\,\tr(\S^\dagger (\partial^2)^{1+k} \S)$
where the LEC $C_k$ behaves like
\begin{equation}
\label{Ck}
C_k \sim \L^{2(1-k)} \sim (n_f^*-n_f)^{2(1-k)\eta/\g_*} \mref^{2(1-k)} \ ,
\end{equation}
and $C_k$ thus diverges when $n_f\to n_f^*$  for $k\ge 2$.  This does not
raise any problem, however.   Any physical quantity calculated in dChPT can
be expressed as $A(1+a_1+a_2+\dots)$, with $A$ the leading order result
and $a_k\propto \e^k$.   Moreover,
while $A$ carries the dimension of the quantity, all the $a_k$ are
dimensionless.     But the only allowed dependence of the $a_k$ on $\L$
is through the expansion parameters of Eq.~(\ref{eps}),
with $a_k\sim (n_f^*-n_f)^{k\eta}$.\footnote{%
This also holds in the small-mass regime, because of the power counting
defined in Eq.~(\ref{powerc}).}   An explicit example can be found in Ref.~\cite{NLO},
in which $M_\p$ and $F_\p$ were calculated to next to leading order.

\vspace{3ex}
\section{\label{CFPS} The colliding fixed point scenario}
We now turn to the second scenario, in which the beta function near the IRFP and
approaching the conformal sill takes the form~(\ref{betagstar}).   When $n_f$
approaches $n_f^*$ from below $r\to 0$, following Eq.~(\ref{r0}), at which point the
theory develops an IRFP.   For $n_f>n_f^*$ this IRFP splits into
two fixed points, with the smaller one an IRFP, and the larger one
an ultraviolet fixed point (UVFP).
Figure~\ref{collidfig} provides a pictorial representation of this scenario.
We define $\gmax^2$ as the coupling for which the local maximum of the
beta function is attained.   Only when $n_f=n_f^*$ is $\gmax^2$ an IRFP;
for $n_f>n_f^*$ there is an IRFP at a value $g^2_*$ smaller than $\gmax^2$.

There is no interplay with the dynamical realization of chiral symmetry,
and, in this scenario, the coupling  $g_c^2=g^2(\L)$
where chiral symmetry gets broken has to be larger than and not close
to $\gmax^2$.   If $g_c^2$ were to be smaller than
$\gmax^2$, chiral symmetry breaking and confinement would occur before one
reaches $\gmax^2$, and the region beyond $g_c^2$ would not be physically
relevant.   In this section we will thus assume that always $g^2_c>\gmax^2$.
We will see that the consequences of this scenario are quite
different from those of the chiral symmetry breaking scenario of Sec.~\ref{chiral}.

\begin{figure}[t]
\begin{center}
\includegraphics*[width=9cm]{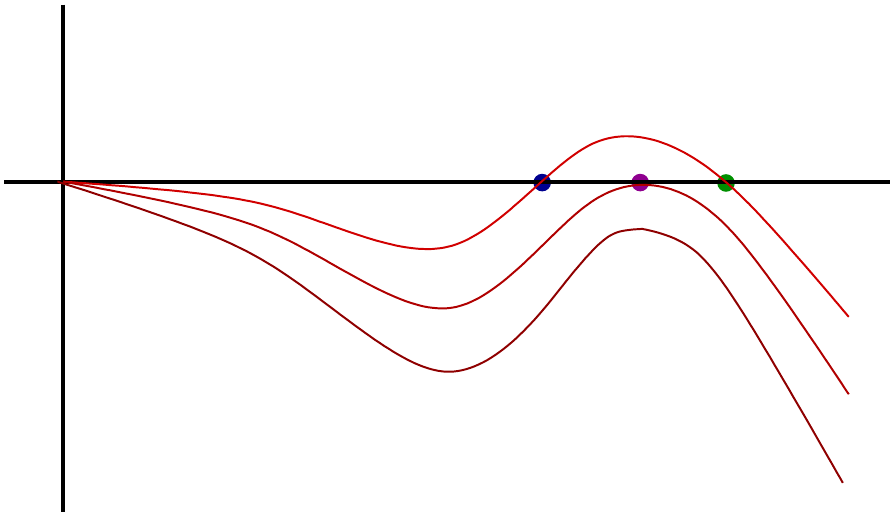}
\end{center}
\begin{quotation}
\floatcaption{collidfig}%
{A cartoon of the beta function according to the colliding fixed point
scenario of Sec.~\ref{CFPS}.
From the bottom up, the curves correspond to increasing $n_f$.
The conformal sill $n_f^*$ corresponds to the curve that just touches the $\b=0$
axis and then turns back.  The bottom curve exemplifies a ``walking''
behavior, which is slowest near the local maximum $g_0^2$ of the beta function.
Beyond it, the rate of growth of the coupling with decreasing scale
picks up again.  The top curve, for a theory with $n_f>n_f^*$,
exhibits a UVFP to the right of the IRFP.
}
\end{quotation}
\vspace*{-4ex}
\end{figure}

For $r>0$, \ie, below the sill, the solution of Eq.~(\ref{betagstar}) is
\begin{equation}
\label{solscen2}
g^2(\m)=\gmax^2-\sqrt\frac{r}{s}\,\tan\left(\sqrt{rs}\log\frac{\m}{\mmax}\right)\ ,
\end{equation}
where $\mmax$ is the scale at which $g^2(\mmax)=\gmax^2$.   This solution
is only valid in the region in which $g^2(\m)$ is close to $\gmax^2$, which
means that $\sqrt{r}$ times the tangent in Eq.~(\ref{solscen2}) has to be small.

Thus, if indeed $g_c^2$ is not close to $\gmax^2$, the scale $\L$ at which
$g^2(\L)=g_c^2$ is such that the tangent in Eq.~(\ref{solscen2}) has to be
large, which happens when its argument approaches $-\p/2$.  (Recall that
$\L<\mmax$ so that the argument of the tangent becomes negative.)
At these scales,
the solution~(\ref{solscen2}) is no longer a quantitatively  good approximation,
because, by assumption, the beta function only  takes the form~(\ref{betagstar})
for scales close to $\mmax$.   However, qualitatively, the form~(\ref{solscen2})
helps us understand the behavior of $\L$ in this scenario.

Requiring the argument of the tangent to approach $-\p/2$ translates into
\begin{equation}
\label{Lscaling2}
\frac{\L}{\mmax}\approx\mbox{exp}\left(-\frac{\p}{2\sqrt{rs}}\right)
=\mbox{exp}\left(-\frac{c_\L}{(n_f^*-n_f)^{\zeta/2}}\right)\ ,\qquad c_\L
=\frac{\p}{2\sqrt{r_0  s_0}}\ .
\end{equation}
What is important here is that the constant $c_\L$ is $\co(1)$, not its
precise value as given above.
Equation~(\ref{Lscaling2}) suggests that
the chiral symmetry breaking scale $\L$ vanishes exponentially fast when the
conformal sill is approached.   As in Sec.~\ref{1stscenario}, let us
rephrase this in terms of a reference scale $\mref$, at  which the
beta function satisfies $\b(\gref^2)=-\e_0$, with, as before,
$\gref^2=g^2(\mref)$.  In this case there are two solutions,
and we select the one for which $\gref^2<\gmax^2$, which implies $\mref>\mmax$.
By reasoning similar to the argument leading to Eq.~(\ref{Lscaling2}), we find
\begin{equation}
\label{Lscaling3}
\frac{\mref}{\mmax}\approx\mbox{exp}
\left(\frac{c_{\rm ref}}{(n_f^*-n_f)^{\zeta/2}}\right)\ ,
\end{equation}
and thus, combining with Eq.~(\ref{Lscaling2}),
\begin{equation}
\label{Lomuref}
\frac{\L}{\mref}\approx\mbox{exp}
\left(-\frac{c_{\rm ref}+c_\L}{(n_f^*-n_f)^{\zeta/2}}\right)\ .
\end{equation}
While it is clear that the $n_f^*-n_f$ dependence of Eq.~(\ref{Lomuref})
will obliterate any power-like dependence, let us proceed as in Eq.~(\ref{combine}).
Again, we keep $m/\mref$ fixed, leading to
\begin{eqnarray}
\label{combine2nd}
\frac{F_\p}{m}=\frac{F_\p}{\L}\frac{\L}{m}&\sim&
\left(\frac{m}{c_1\L}\right)^{\frac{1}{1+\g_*}}
\,\frac{\L}{\mref}\,\frac{\mref}{m}\\
&\sim&\left(\frac{\mref}{m}\right)^{\frac{\g_*}{1+\g_*}}
\mbox{exp}\left(-\frac{\g_*}{1+\g_*}\,
\frac{c_{\rm ref}+c_\L}{(n_f^*-n_f)^{\zeta/2}}\right)
(n_f^*-n_f)^{-\frac{\eta}{1+\g_*}}\ .
\nonumber
\end{eqnarray}
For $n_f\to n_f^*$ this will vanish exponentially fast,
violating our basic observation that $F_\p/m$  should not vanish or diverge
while crossing the conformal sill when $m$ is kept fixed in terms of $\mref$.
This outcome differs drastically from that of Sec.~\ref{chiral}, where a similar
argument led to a more detailed understanding of critical exponents by
combining the scaling predicted by the beta function and dChPT.

The simplest explanation of the paradox uncovered above is that dChPT
does not apply, and, in particular,
that there is no parametrically light dilaton
if indeed the beta function~(\ref{betagstar}) describes the walking behavior
of the underlying theory near the conformal sill.
In the chiral limit or for $m$ small enough,
pions will appear in the theory for $n_f<n_f^*$
because of the chiral symmetry breaking at the
scale $\L$.   However, this scale is far removed from the scale $\mmax$
around which the beta function is small, unlike in the case of the scenario
investigated in Sec.~\ref{1stscenario}; there is no reason for $\b(g^2(\L))$
to be small.

Returning to the massive case, let us first
consider the choice $0<m\;\ltap\;\L$.  Assuming that confinement happens
at the same scale as chiral symmetry breaking \cite{Casher:1979vw},
 hadronic bound states only form when the theory is allowed to reach
this scale.\footnote{One way to prevent the theory from reaching
the scale $\L$ is to put it in a spatial volume with linear size $L\ll1/\L$.}
Pions will be light because they
are the pseudo Nambu-Goldstone bosons for chiral symmetry breaking; but there
is no reason that the lightest $0^{++}$ meson will be parametrically light,
because scale invariance is severely broken by a large (negative) beta function.
The situation is qualitatively the same as in QCD.

If we increase the fermion mass $m$ to approach the scale $\mmax$,
we will have $m\gg\L$, which is far from the chiral regime, and pions
will cease being parametrically light; instead, we expect $M_\p\;\ltap\; 2m$,
because the coupling near this scale is much smaller than its value
at the scale $\L$ needed for confinement.\footnote{%
The pion will look more like a quarkonium bound state
for heavy quarks in QCD.}
Because of inequalities \cite{Weingarten:1983uj,Witten:1983ut,Nussinov:1983hb},
the $0^{++}$ mass is bounded from below by the pion mass,
and thus also not parametrically light.   In short, it seems most likely that no
parametrically light dilaton will occur in this scenario, even though a region
exists in which the coupling is walking.
A key difference with the ChSB scenario of Sec.~\ref{1stscenario}
is that the coupling is ``running again'' by the time the
chiral symmetry breaking scale $\L$ is reached.

\vspace{3ex}
\section{\label{discussion} Discussion}

In this paper, we investigated two scenarios for the approach to the conformal
window in $\SU(N_c)$ gauge theories with $N_f$ fermions in the fundamental
representation.   These two scenarios are anchored
in the beta functions~(\ref{betagc}) for the ChSB scenario,
and~(\ref{betagstar}) for the CFP scenario.
Our aim was to investigate whether a light dilaton occurs
in the theory near the conformal sill depending on which of these two scenarios
best describes the actual  behavior of the underlying theory.    We limited
ourselves to these two scenarios which are based on a well-defined model
for the beta function for the walking coupling, even though other discussions
of the approach to the conformal window have been
presented in the literature \cite{GGS,CM}.

For both scenarios, we confronted the scaling predicted by their beta functions
with the approximate hyperscaling predicted by dChPT.   The main focus
was the behavior of the ratio of the pion decay constant $F_\p$ and the
fermion mass $m$.  If we hold $m$ fixed in terms of a reference scale
independent of $n_f$, the ratio $F_\p/m$ should smoothly cross over from
the chiral symmetry breaking phase below the sill located at $n_f^*$
into the conformal window above it.   We found that this indeed happens in the
ChSB scenario based on the beta function of Eq.~(\ref{betagc}),
while it does not in the CFP scenario based on the beta
function of Eq.~(\ref{betagstar}).   This leads to the conclusion that the
first scenario is consistent with dChPT and the existence of a light dilaton,
whereas the second scenario is not.

The claim that no light dilaton occurs in the CFP scenario is not new,
and was, for instance, also  considered in Ref.~\cite{GRZ}.
It was observed that a walking regime, by itself, is not sufficient
for a light dilaton to appear as a pseudo Nambu-Goldstone boson
as it would also require the spontaneous breaking of conformal symmetry.
In this light, we consider the likely absence of a light dilaton in
the CFP scenario a natural outcome:
there is no indication that conformal symmetry, which,
inside the conformal window emerges in the deep
infrared of the underlying theory, occurs in a spontaneously broken mode.

The situation is different, however, according to the ChSB scenario.
The hard breaking of scale invariance {\it at the scale of
spontaneous chiral symmetry breaking} is parametrically small,
and this gives rise to a light dilaton.
This observation is at the heart of the assumptions leading to
the construction of dChPT \cite{GSEFT}.
In both scenarios, we found that the ChSB scale $\L$ (which
sets the scale of the LECs $\hf_{\p,\t}$ and $\hB_{\p,\t}$)
vanishes at the conformal sill in terms of the UV scale $\mref$,
consistent with the expectation that
the physics inside the conformal window near the IRFP is scale invariant.
In the CFP scenario this scaling is exponentially fast in the distance to the
sill, and cannot be matched to dChPT.  Only in the ChSB scenario the
scaling is power like and consistent with dChPT.
In the latter case, when the value $g_*^2$ of the IRFP
increases with decreasing $n_f$, eventually $g_*^2$ becomes larger
than the critical coupling $g_c^2$ for chiral symmetry breaking, and
chiral symmetry gets broken before any potential IRFP is reached;
the theory moves out of the conformal window.   As a consequence, the
dilaton picks up a small mass governed by the smallness of the beta function
at the ChSB scale $\L$.

In principle, the two scenarios can be tested by simulating these theories
on the lattice.   The results from lattice simulations are limited, because
in strongly coupled theories with a walking regime it is particularly difficult
to study the continuum limit numerically, and little work in this direction has
been done in the study of the spectrum of these theories.
At present, there is lattice evidence in favor of the ChSB scenario:
(a) lattice simulations of the
$\SU(3)$ gauge theory with eight flavors find a $0^{++}$ meson approximately
degenerate with the pion (quite unlike the case of QCD)
\cite{LSD1,LatKMI,LSD2};\footnote{%
  Similarly, a light $0^{++}$ meson was found in the so-called
sextet model, where the fermions are not in the fundamental representation
\cite{sextetconn,sextet1,sextet2,Kutietal}.}
(b) numerical study of the beta function
for the $\SU(3)$ theory with ten flavors finds a zero at $g_*^2\approx 15$
(where the coupling was defined in the massless gradient flow scheme)
\cite{Nf10}.
It was also found that the beta function has a positive slope at the
IRFP, and beyond $g_*^2$ it does not
show any tendency to level off, let alone turn around,
as would be needed to support the CFP scenario.\\

\myskip
{\em Noted added.}\ While completing this paper we became aware of
a near-complete paper by O.~Aharony, T.~Dumitrescu, and J.~Qian \cite{ADQ},
which also discusses scenarios for the onset of the conformal sill
though from a different perspective.  That paper discusses in particular the
colliding fixed points scenario, as well as one scenario that supports
a light dilaton.  It would be interesting to compare
the latter scenario and our chiral symmetry breaking scenario,
as both give rise to a parametrically light dilaton.

\vspace{3ex}
\noindent {\bf Acknowledgments}
\vspace{2ex}

This material is based upon work supported by the U.S. Department of
Energy, Office of Science, Office of High Energy Physics,
Office of Basic Energy Sciences Energy Frontier Research Centers program
under Award Number DE-SC0013682 (MG).
YS is supported by the Israel Science Foundation under grant no.~1429/21.

\vspace{5ex}

\end{document}